\documentclass[galaxies,article,accept,moreauthors]{Definitions/mdpi} 

\usepackage{upgreek}
\firstpage{1} 
\pubvolume{1}
\issuenum{1}
\articlenumber{0}
\pubyear{2026}
\copyrightyear{2026}
\datereceived{ } 
\daterevised{ } 
\dateaccepted{ } 
\datepublished{ } 

\usepackage{gensymb}
\usepackage{graphicx}

\graphicspath{{fig/}}

\newcommand{\kms}{\mbox{$\mathrm{km\,s^{-1}}$}}
\newcommand{\Ha}{\mbox{${\mathrm H\alpha}$}}
\newcommand{\Hb}{\mbox{${\mathrm H\beta}$}}

\newcommand{\Ion}[2]{#1{\,\scriptsize #2}}

\newcommand{\Lines}[3]{\Ion{$[$#1}{#2}$]$\,$\lambda\lambda$\,#3}

\Title{Spatially resolved spectroscopy of the planetary nebula Sh\,2-216: ionization structure and kinematics}

\Author{Juan-Juan Ren$^{1}$\orcidA{}$^{*}$, 
Wei Zhang$^{1,2}$\orcidG{}, 
Chao Liu$^{1}$\orcidK{}, 
Chao-Jian Wu$^{1,2}$\orcidM{}, 
Jian-Jun Chen$^{1}$\orcidN{}, and 
Hong Wu$^{1,2}$\orcidF{}}

\AuthorNames{Juan-Juan Ren, Wei Zhang, Chao Liu, Chao-Jian Wu, Jian-Jun Chen and Hong Wu}

\address{%
$^{1}$ \quad National Astronomical Observatories, Chinese Academy of Sciences, Beijing 100101, China; jjren@nao.cas.cn\\
$^{2}$ \quad CAS Key Laboratory of Optical Astronomy, National Astronomical Observatories, Chinese Academy of Sciences, Beijing 100101, China}

\corres{Correspondence: jjren@nao.cas.cn}

\abstract{We present LAMOST MRS-N spectra at R\,$\sim$\,7500 of the nearby evolved planetary nebula Sh\,2-216, spatially sampling the 1.6$^{\circ}$-diameter nebula with more than 500 fibers. The nebula is of low excitation (median [\Ion{N}{II}]/\Ha\,=\,1.60, [\Ion{S}{II}]/\Ha\,=\,0.98) and highly rarefied, with more than half of the sightlines at the [\Ion{S}{II}] low-density limit, and the typical electron density ($n_{\mathrm{e}}$) is $\lesssim 10^{2}\,\mathrm{cm^{-3}}$. The optically bright eastern rim has the lowest [\Ion{S}{II}]/\Ha. There is no evidence for a significant enhancement of $n_{\mathrm{e}}$ in that rim. Its brightness is due to path length along the limb-brightened rim rather than to shock compression. A weak shock in the faint outer envelope cannot be excluded, but the density there remains $\sim 10^{2}\,\mathrm{cm^{-3}}$. The velocity field is quiet, with systemic velocity relative to the local standard of rest $V_{\mathrm{LSR}}=+$3.3\,\kms. The line-of-sight velocity amplitude is compatible with $v_{\mathrm{exp}}<4\,\mathrm{km\,s^{-1}}$ of \citet{Reynolds1985ApJ...288..622R}. The geometry is that of stage 3 of the Wareing--Zijlstra--O'Brien (WZO) sequence, and the leading rim is consistent with shaping by a magnetized interstellar medium (ISM).}


\begin{document}


\section{Introduction}
\label{intro}

Planetary nebulae (PNe) represent a brief yet fundamental phase in the evolution of low- and intermediate-mass stars ($\sim$\,0.8\,--8\,M$_{\odot}$), linking the asymptotic giant branch (AGB) and white dwarf (WD) stages \citep{Kwitter2022PASP..134b2001K,Kwok2024Galax..12...39K}. After the stellar envelope is ejected and ionized by the hot remnant core, the nebula expands into the ambient interstellar medium (ISM). As PNe expand and evolve, their interaction with the ambient ISM becomes increasingly important, affecting both their morphology and kinematics \citep{Ali2012A&A...541A..98A, Ali2013A&A...558A..93A}.

Sh\,2-216 is among the nearest, oldest (about 660\,000\,years) \citep{Napiwotzki1999A&A...350..101N} and most extended PNe currently known. It was originally catalogued as an \Ion{H}{II} region \citep{Sharpless1959ApJS....4..257S} and later identified as a PN from strong [\Ion{N}{II}] and [\Ion{S}{II}] emission lines \citep{Fesen1981ApJ...245..131F}. Subsequent high-resolution Fabry-Perot scans confirmed its nature as an extremely old PN, exhibiting a remarkably low expansion velocity of $<$\,4\,\kms\ \citep{Reynolds1985ApJ...288..622R}. Narrow-band imaging in \Ha\ and [\Ion{N}{II}] shows that Sh\,2-216 has a bright eastern rim, attributed to PN--ISM interaction, and an angular diameter of 1.6$^\circ$ \citep{Tweedy1995ApJ...447..257T}. The Hong Kong/AAO/Strasbourg \Ha\ (HASH) planetary nebula database \citep{2016JPhCS.728c2008P} lists Sh\,2-216 as a true PN (PNG\,158.6$+$00.7), with an optical diameter of 6000$^{\prime\prime}$ and a round morphology with one-sided enhancement (Rars), consistent with the 1.6$^\circ$ and bright eastern rim adopted here.

The central star (CS) WD~0439$+$466 (LS\,V$+46^{\circ}$21) \citep{Reynolds1985ApJ...288..622R} is one of the brightest known DAO-type white dwarfs ($m_{\mathrm{V}}=12.67$) \citep{Cheselka1993AJ....106.2365C, Tweedy1992MNRAS.259..315T}. The photospheric properties ($T_{\mathrm{eff}}=95\pm2\,\mathrm{kK}$, $\log g=6.9\pm0.2$) were determined with high-resolution \textit{FUSE} and \textit{HST} ultraviolet spectra \citep{Rauch2007A&A...470..317R}. For this star, \textit{Gaia} DR4 does not list a parallax, while \textit{Gaia} DR3 gives a parallax of $7.8395\pm0.0480$\,mas. After the zero-point correction of \citet{Lindegren2021A&A...649A...4L}, the distance \citep{Luri2018A&A...616A...9L,Gaia2023A&A...674A...1G} is $126.95\pm0.77$\,pc, in agreement with the trigonometric parallax distance of $129$\,pc ($1\sigma$ range $124$--$135$\,pc) from \citet{Harris2007AJ....133..631H}. There is a discrepancy with the spectroscopic distance, which remains much larger ($224^{+46}_{-58}$\,pc) \citep{Rauch2007A&A...470..317R}. Proper-motion studies indicate that the CS left the geometrical centre of Sh\,2-216 about $45\,000$\,yr ago \citep{Kerber2004A&A...420..207K}, with the displacement attributed to the PN--ISM interaction \citep{Reynolds1985ApJ...288..622R, Tweedy1995ApJ...447..257T}.

\citet{Tweedy1995ApJ...447..257T} suggested that the ISM magnetic field is shaping the morphology of Sh 2-216, and the ISM magnetic pressure is likely the dominant factor shaping the nebula. \citet{Ransom2008ApJ...684.1009R} presented 1420 MHz polarization images, probing the magnetic field in Sh 2-216, which indicate that the interstellar magnetic field is being pushed outward by the expanding shell. A low-polarized-intensity arc (0.2$^\circ$\,$\times$\,0.7$^\circ$) in the northeast portion was observed and was coincident with the optically identified PN--ISM interaction region. \citet{Wu2011AJ....141..104W} analyzed the orbit of Sh\,2-216 and found that it belongs to the thin-disk population and is in the WZO~3 stage (i.e., the CS lies toward the upstream rim and the geometric centre of the nebula lies downstream) \citep{Wareing2007MNRAS.382.1233W}. The observed PN--ISM interaction can be explained when considering magnetic field in the models \citep{Wu2011AJ....141..104W}.

Previous imaging and radio polarization have established the morphology, the slow expansion, the stellar offset and a magnetized interaction, mainly from narrow-band imaging \citep{Tweedy1995ApJ...447..257T} and radio polarization \citep{Ransom2008ApJ...684.1009R}. Spatially resolved maps of emission-line ratios, electron density, and velocity field over the full angular extent of the nebula have not been available. The LAMOST Medium-Resolution Spectroscopic survey of Galactic Nebulae (MRS-N) \citep{Wu2021RAA....21...96W} now provides that spatial sampling. 

Here we use MRS-N spectra at R\,$\sim$\,7500 to map the [\Ion{N}{II}]/\Ha, [\Ion{S}{II}]/\Ha, the [\Ion{S}{II}] electron density and the large-scale velocity field across Sh\,2-216. [\Ion{N}{II}]/\Ha\ and [\Ion{S}{II}]/\Ha\  trace the ionization structure from the bright eastern rim to the faint outer envelope. The [\Ion{S}{II}] electron density tests whether the eastern rim is bright because the line of sight passes through a long path of ionized gas, or because a shock has raised $n_{\mathrm{e}}$. The velocity field tests whether the rim is kinematically distinct from the interior, and whether the large-scale motion agrees with the PN--ISM interaction already inferred from the CS offset. The structure of this article is as follows. Section\,2 describes the observations and data reduction. Section\,3 presents the maps. Section\,4 discusses the ionization structure and the implications for PN--ISM interaction. The conclusions are given in the last Section.

\section{Observations and data reduction}

The Large sky Area Multi-Object fiber Spectroscopic Telescope (LAMOST, also known as Guo Shou Jing Telescope) is a 4-meter effective aperture quasi-meridian reflecting Schmidt telescope with a 5$^\circ$ diameter field of view and 4000 fibers distributed across its focal plane \citep{Cui2012RAA....12.1197C, Wang1996ApOpt..35.5155W, Su2004ChJAA...4....1S, Zhao2012RAA....12..723Z}. In addition to its low-resolution survey, LAMOST has operated a medium-resolution spectroscopic survey (MRS, R\,$\sim$\,7500) \citep{Liu2020arXiv200507210L} since LAMOST-II, which provides spectra covering 4950--5350\,\AA\ (blue-channel) and 6300--6800\,\AA\ (red-channel). As a sub-survey of MRS,  the Galactic Nebulae survey (MRS-N) \citep{Wu2021RAA....21...96W} mainly focuses on the emission nebulae on the Galactic plane (40$^\circ$\,$<$\,l\,$<$\,215$^\circ$, $-$5$^\circ$\,$<$\,b\,$<$\,5$^\circ$), targeting \Ion{H}{II} regions, supernova remnants (SNRs), PNe and Herbig-Haro objects \citep{Wu2021RAA....21...96W}. Owing to its wide field, the LAMOST MRS-N survey provides sparse spatial sampling that is sufficient for IFU-like studies of nearby large nebulae such as Sh\,2-216.

\begin{figure}
\begin{center}
\includegraphics[width=\columnwidth]{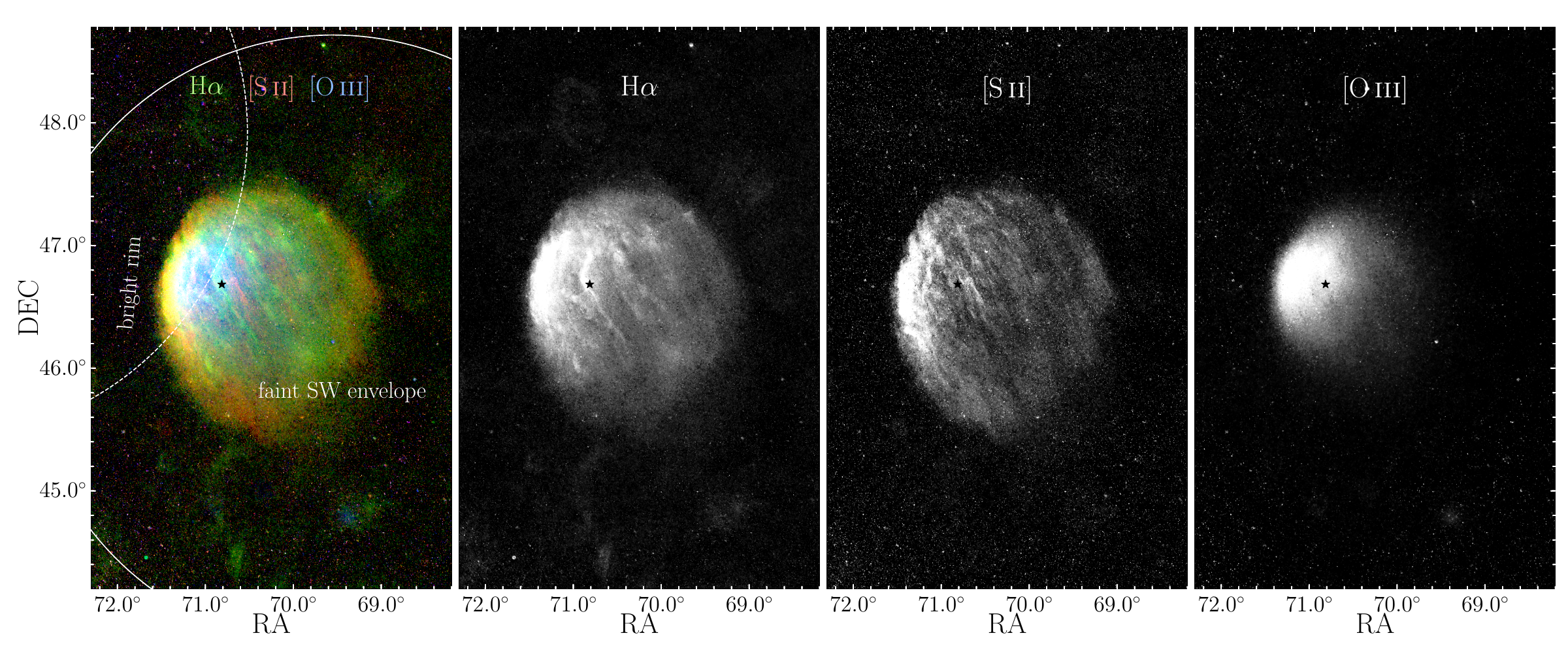} 
\caption{The NSNS images of Sh\,2-216. Left: colour composite image with \Ha\ (green), [\Ion{S}{II}] (red) and [\Ion{O}{III}] (blue). The bright eastern rim and the faint south-western envelope are labelled. The remaining panels are the individual \Ha, [\Ion{S}{II}] and [\Ion{O}{III}] images. The black star marks the central star WD 0439$+$466. The white solid and dashed circles show the $5^\circ$ fields of plates 20211111-NT043805N461401N01 and 20230114-NT045704N475243N01.}
\label{fig:plates}
\end{center}
\end{figure}

Two MRS-N plates were observed covering Sh\,2-216, i.e. 20211111-NT043805N461401N01 and 20230114-NT045704N475243N01. The 5$^{\circ}$ fields of the two plates are shown on the Northern Sky Narrowband Survey (NSNS) \citep{Ziegenbalg2025RNAAS...9..227Z} image in Figure\,\ref{fig:plates}. The observational data are reduced using the dedicated MRS-N data reduction pipeline \citep{Wu2022RAA....22g5015W}, which applies cosmic-ray removal, merging of sub-exposures, fitting of sky emission lines and wavelength re-calibration \citep{Ren2021RAA....21...51R}, as well as geocoronal \Ha\ sky line subtraction \citep{Zhang2021RAA....21..280Z}. After rejecting the stellar spectra and low-quality spectra that fail the quality cuts (the integrated S/N of the Gaussian-fit\,$>$\,10 in \Ha, [\Ion{N}{II}] and [\Ion{S}{II}], the Gaussian-fit radial velocity uncertainty $<$\,3\,\kms, and relative amplitude uncertainty $<0.5$), 532 emission-line spectra remain for the measurements and analyses below. 

\begin{figure}
\begin{center}
\includegraphics[width=\textwidth]{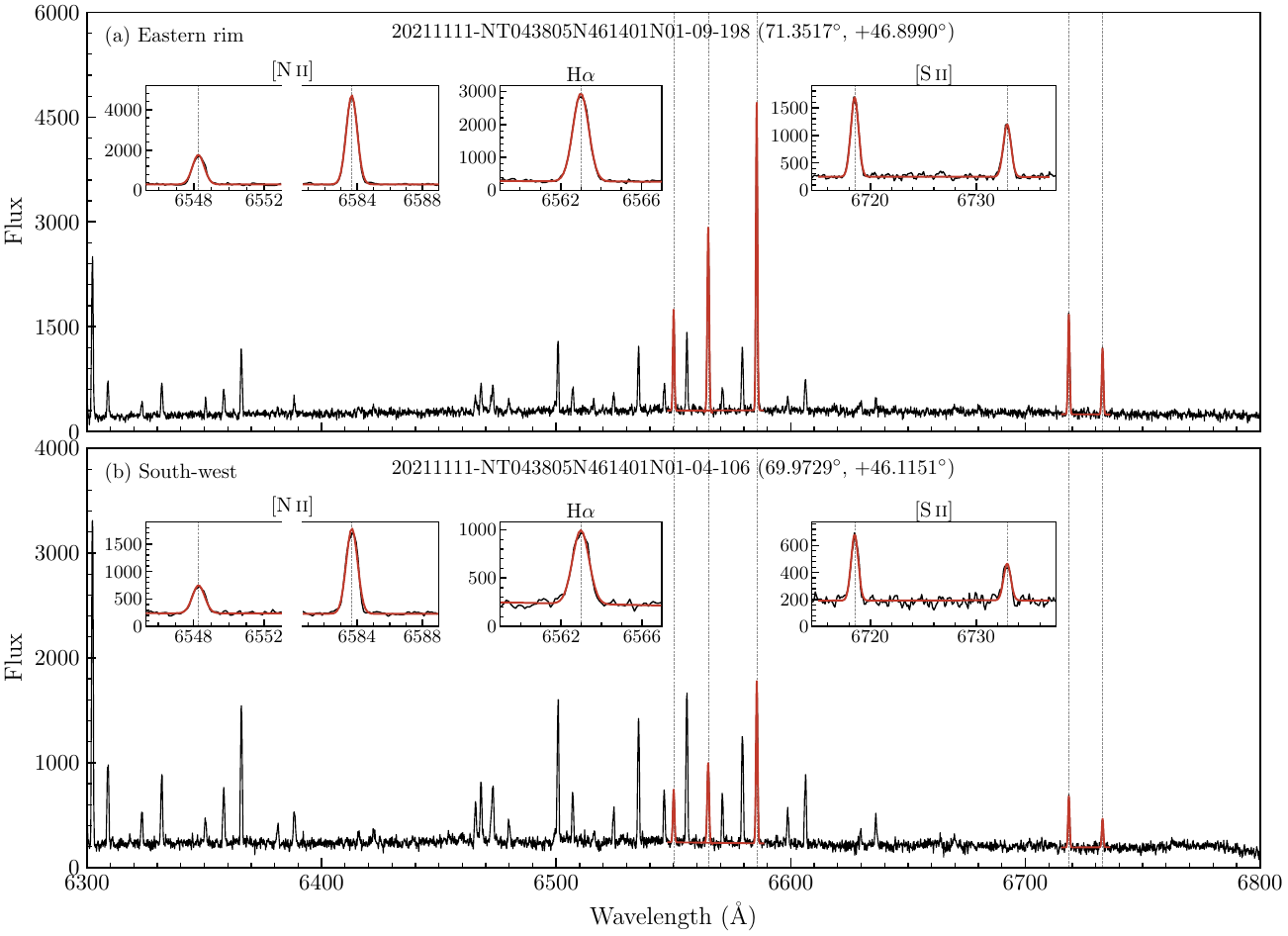}
\caption{Two example MRS-N red-channel spectra of Sh\,2-216. Panel (a) and (b) show the example spectrum from the bright eastern rim (Spectrum ID: 20211111-NT043805N461401N01-09-198) and the faint south-western envelope (Spectrum ID: 20211111-NT043805N461401N01-04-106) respectively. The red curves show the Gaussian fitting results. Vertical gray dashed lines mark the fitted line centers. Note that in the spectra the geocoronal \Ha\ emission is subtracted \citep{Zhang2021RAA....21..280Z}, the other emission lines in the red-channel spectra are skylines which are not subtracted as they have no overlap with \Ha, \Lines{N}{II}{6548,\,6584}, and \Lines{S}{II}{6717,\,6731} we used.}
\label{fig:example_spectra}
\end{center}
\end{figure}

The \Ha, [\Ion{N}{II}], [\Ion{S}{II}] emission-lines are Gaussian fitted by using  {\sc lmfit} package \citep{newville_matthew_2014_11813}, thus the central wavelength, flux, and width can be extracted. Figure~\ref{fig:example_spectra} shows two example red-channel spectra with one from the bright eastern rim, and another from the faint south-western envelope. The fitted radial velocities (RVs) are converted to the Local Standard of Rest (LSR) frame (i.e., V$_{\mathrm{LSR}}$), adopting the solar peculiar motion relative to the LSR as $(U_{\odot}, V_{\odot}, W_{\odot})$\,=\,(10.6, 10.7, 7.6)\,\kms\citep{Reid2019ApJ...885..131R}. Line ratios are measured within each spectrum as $F$(\Lines{N}{II}{6548,\,6584})/$F$(\Ha) (hereafter [\Ion{N}{II}]/\Ha) and $F$(\Lines{S}{II}{6717,\,6731})/$F$(\Ha) (hereafter [\Ion{S}{II}]/\Ha).

The red-channel spectra also cover [\Ion{O}{I}] $\lambda\lambda$6300,\,6363 and \Ion{He}{I} $\lambda$6678. But the [\Ion{O}{I}] features are dominated by terrestrial airglow, thus cannot be used as a nebular diagnostic. \Ion{He}{I} $\lambda$6678 is undetected in individual fibers. The blue-channel includes [\Ion{O}{III}] $\lambda\lambda$4959,5007 but not \Hb, and [\Ion{O}{III}] itself is only marginally present in a stack of the brightest sightlines. Without usable [\Ion{O}{I}]/\Ha\ and [\Ion{O}{III}]/\Hb, a Baldwin-Phillips-Terlevich (BPT) diagram is not constructed \citep{Baldwin1981PASP...93....5B,Veilleux1987ApJS...63..295V} in this study. Section\,3.2 presents [\Ion{N}{II}]$\lambda$6584/\Ha\ and [\Ion{S}{II}]/\Ha\ on the Sabbadin–Minello–Bianchini (SMB) diagram \citep{Sabbadin1977A&A....60..147S}, using the line of \citet{Kniazev2008MNRAS.384.1045K}. The analysis below is confined to \Ha, [\Ion{N}{II}] and [\Ion{S}{II}].

\section{Analysis and results}

\subsection{Morphology}

\begin{figure*}[t]
\begin{center}
\includegraphics[width=\textwidth]{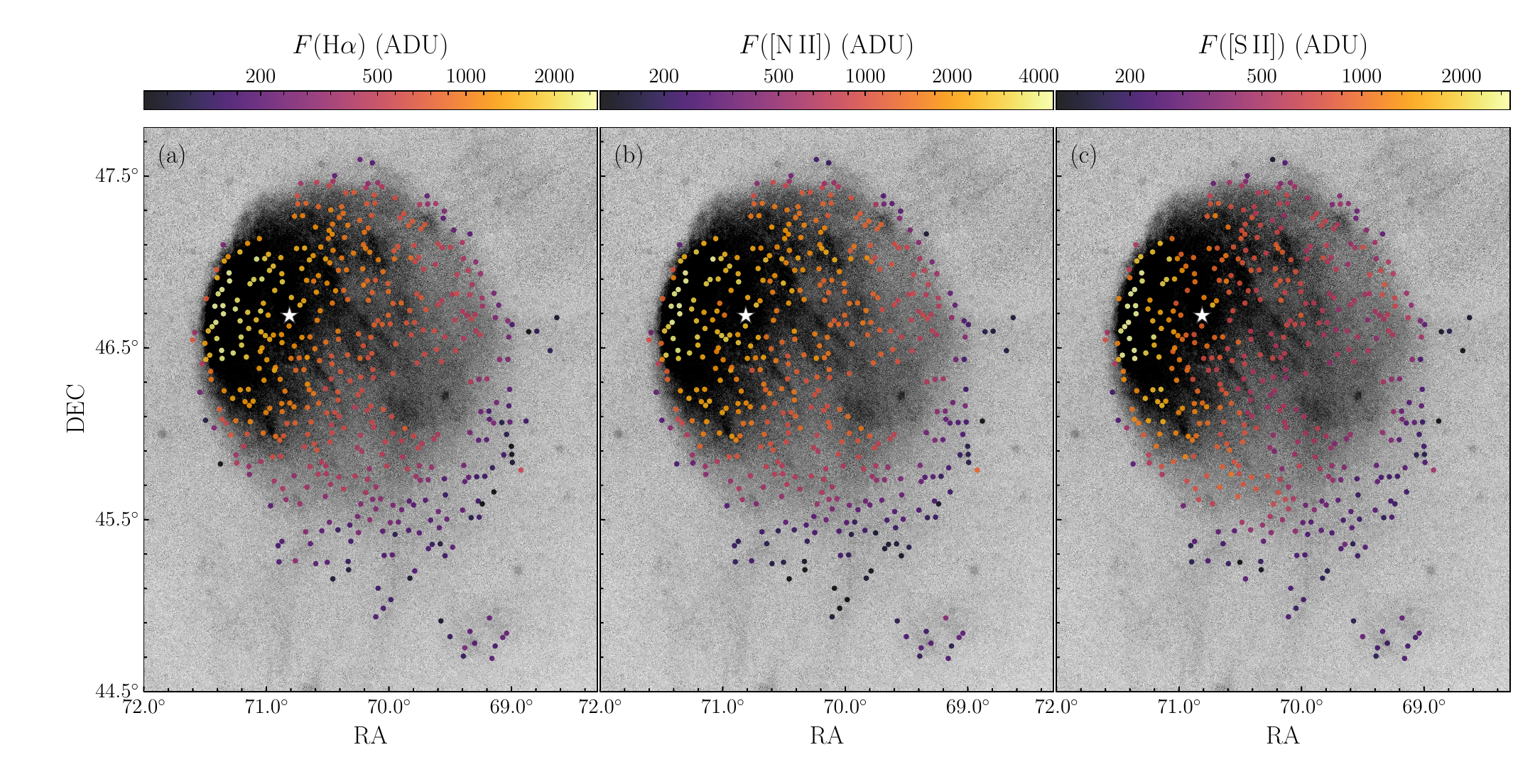} 
\caption{Relative line flux maps of the PN Sh\,2-216 from LAMOST MRS-N fiber spectra (plate 20211111-NT043805N461401N01). Panels show (a) \Ha, (b) the summed \Lines{N}{II}{6548,\,6584} doublet, and (c) the summed \Lines{S}{II}{6717,\,6731} doublet. Each filled circle is one fiber, colour-coded by the relatively calibrated line flux in ADU units on a logarithmic scale. The overlaid grey-scale image is the Mittelman-di Cicco-Walker (MDW) \citep{Aftab2024AJ....168..260A,Aftab2026AJ....171...17A} \Ha\ mosaic. The white star marks the central star WD 0439$+$466.}
\label{fig:map_line-flux}
\end{center}
\end{figure*}

\begin{figure*}
\begin{center}
\includegraphics[width=\columnwidth]{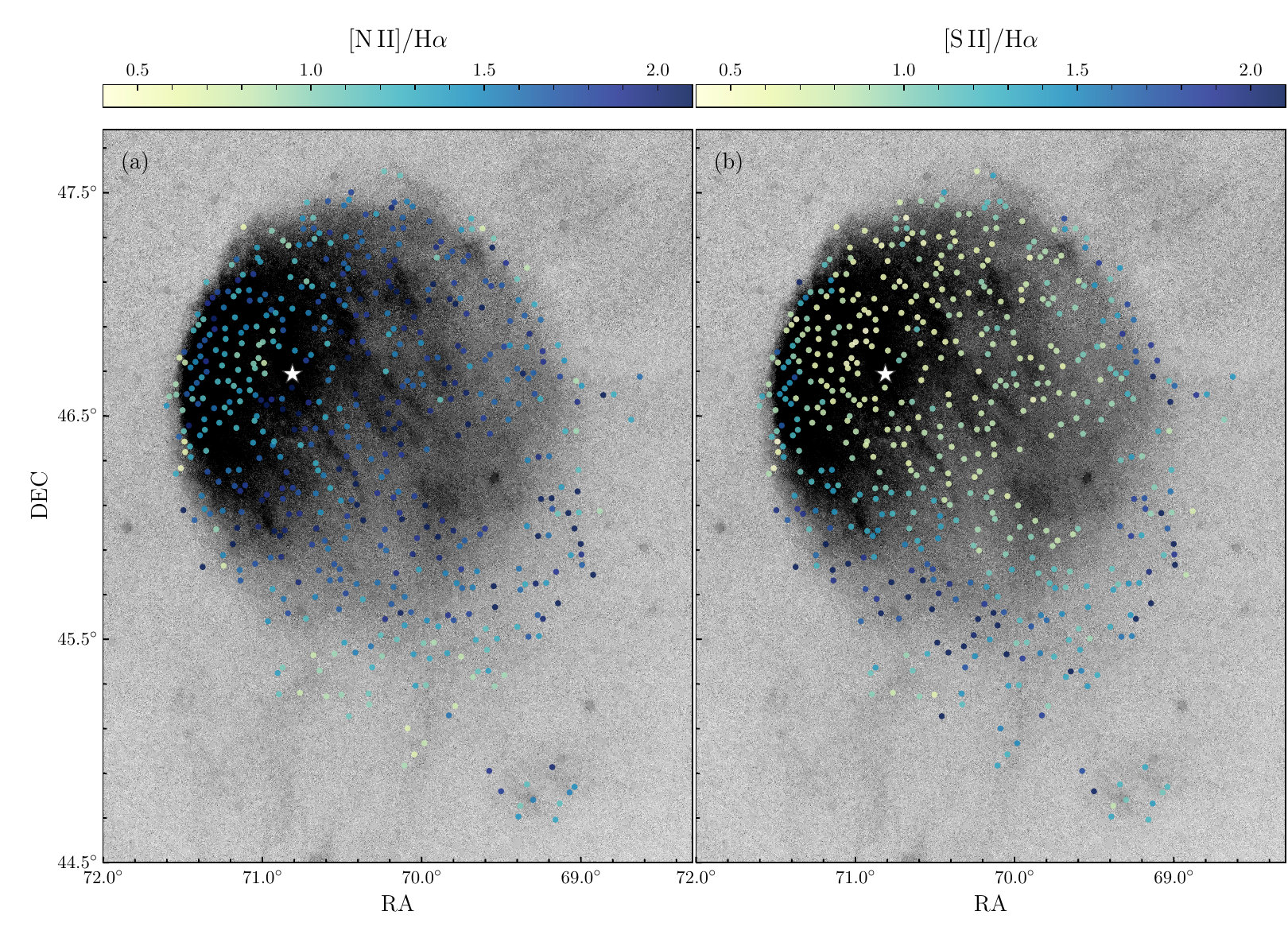} 
\caption{Emission-line ratio maps of the PN Sh\,2-216 from LAMOST MRS-N fiber spectra (from both the plate 20211111-NT043805N461401N01 and 20230114-NT045704N475243N01). Panels show (a) [\Ion{N}{II}]/\Ha\ and (b) [\Ion{S}{II}]/\Ha\, colour-coded by the line ratio on a linear scale, and both panels use the same colour range. The overlaid grey-scale image is the MDW \Ha\ mosaic. The white star marks the central star WD 0439$+$466.}
\label{fig:map_line-ratio}
\end{center}
\end{figure*}

\begin{figure}
\begin{center}
\includegraphics[width=0.95\columnwidth]{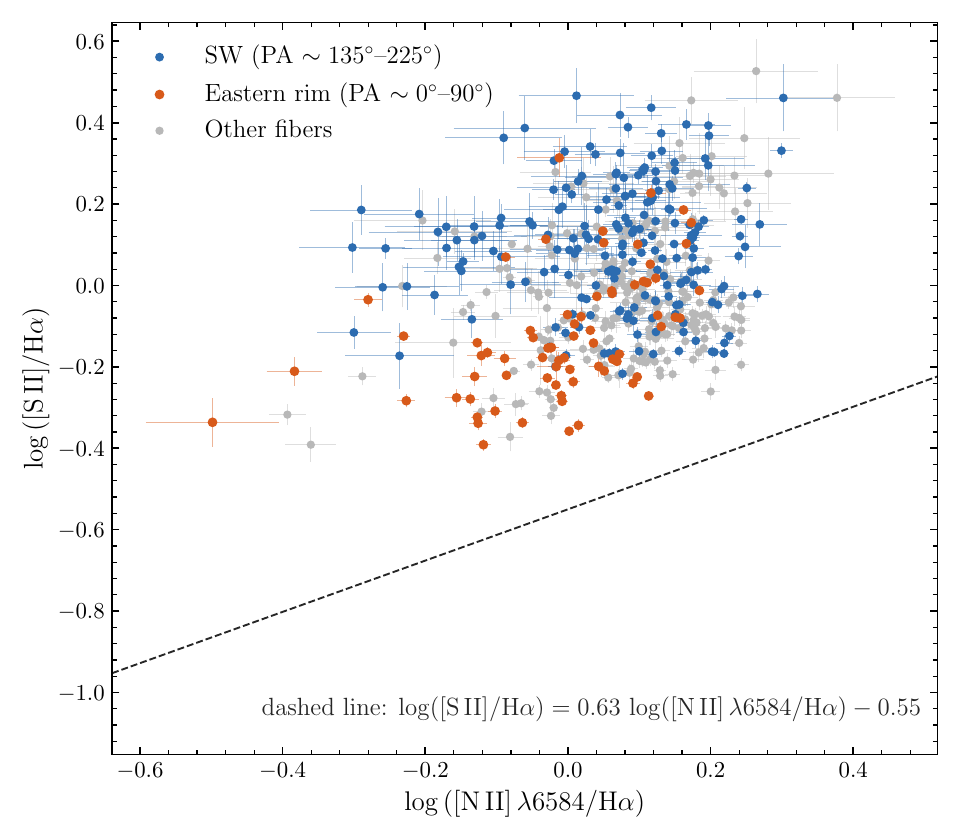} 
\caption{SMB diagram of Sh\,2-216, plotted as log([\Ion{S}{II}]/\Ha) against log([\Ion{N}{II}]$\lambda$6584/\Ha). Note that the [\Ion{N}{II}] ratio uses $\lambda$6584 only, as in \citet{Kniazev2008MNRAS.384.1045K}, rather than the summed doublet in Figure\,\ref{fig:map_line-ratio}. The dashed line is the \citet{Kniazev2008MNRAS.384.1045K} classification criterion to separate \Ion{H}{II} regions and extragalactic PNe with typically weak [\Ion{S}{II}], and the PNe lie below the line. The orange and blue points are the eastern rim (PA\,$\sim$\,0$^{\circ}$--90$^{\circ}$) and south-western envelope (PA\,$\sim$\,135$^{\circ}$--225$^{\circ}$) respectively, while the grey points are the remaining fibers. All 532 fibers lie above the dashed line. This is the inapplicable side of that cut, which does not classify Sh\,2-216 as an \Ion{H}{II} region, and also does not separate the rim from the envelope.}
\label{fig:smb}
\end{center}
\end{figure}

Figure\,\ref{fig:map_line-flux} shows the spatial distribution of relatively calibrated \Ha, [\Ion{N}{II}] and [\Ion{S}{II}] fluxes from plate 20211111-NT043805N461401N01. The fluxes are aligned and placed on a common relative scale using the OH $\lambda$6554 skyline following the relative flux calibration procedure in \citet{Ma2026RAA....26e5010M} and \citet{Zhao2026AJ....172..168Z}. The colour bars are independent and use a logarithmic scale. About 90 per\,cent of the Sh\,2-216 MRS-N spectra come from this plate, which covers the whole nebula. Figure\,\ref{fig:map_line-flux} uses only the spectra from plate 20211111-NT043805N461401N01 which have a common relative scale, and excludes the $\sim$\,10\% of the spectra from plate 20230114-NT045704N475243N01 which are on a different relative scale.

In the NSNS \Ha, [\Ion{S}{II}] and [\Ion{O}{III}] images (Figure\,\ref{fig:plates}) as well as MDW \Ha\ image (Figure\,\ref{fig:map_line-flux}), Sh\,2-216 has a roughly circular ionized envelope with a bright, sharp bow-shaped eastern to north-eastern rim, and a fainter, more diffuse south-western side. The central WD (white star in Figure\,\ref{fig:map_line-flux}) is not coincident with the geometric centre of the nebula. It lies closer to the bright eastern rim, inward of the surface-brightness peak but well offset from the faint western envelope. [\Ion{O}{III}] is more compact and concentrated towards the CS, while [\Ion{S}{II}] is stronger in the outer shell, consistent with the ionization stratification of \citet{Fesen1981ApJ...245..131F}.

The MRS-N fibers cover the main body of this nebula over the displayed field (RA\,$\sim$\,68.3$^\circ$--72$^\circ$, Dec\,$\sim$\,+44.5$^\circ$--+47.8$^\circ$), from the rim through the interior to the western and south-western envelope. Eleven fainter fibers near RA\,=\,69.0$^{\circ}$--69.6$^{\circ}$, Dec\,=\,$+44.7^{\circ}$--$+44.9^{\circ}$ lie on the faint south-western MDW region, 2.0$^{\circ}$--2.3$^{\circ}$ from the WD. Their median [\Ion{S}{II}]/\Ha\ is 1.23 and median [\Ion{N}{II}]/\Ha\ is 1.47, consistent with the south-western envelope (Section\,3.2). They are separated from the next selected fibers by 20$^{\prime}$--40$^{\prime}$, but the ratios give no evidence for a separated nebula.

From Figure\,\ref{fig:map_line-flux}, the MRS-N \Ha\ flux map trace the same large-scale brightness as the MDW \Ha\ image, as expected for the same line. The [\Ion{N}{II}] and [\Ion{S}{II}] flux maps follow \Ha\ because all three lines are strong across this low-excitation nebula. The ionization contrast between the rim and the outer envelope appears in the line ratios (see Section\,3.2), not in the flux maps. The CS offset changes the excitation on the two sides of the star, and the flux maps do not show a young-PN density structure. 

\subsection{Emission-line ratios and ionization structure}

From this subsection onward we use fibers from both MRS-N plates.
Unlike the relative fluxes in Figure~\ref{fig:map_line-flux}, the line ratios are formed within a single spectrum and do not require the plate-wise OH $\lambda$6554 alignment. The two plates may therefore be combined. The sample comprises 532 fibers (473 from the 2021 plate and 59 from the 2023 plate).

Figure\,\ref{fig:map_line-ratio} shows the spatial distributions of line ratios [\Ion{N}{II}]/\Ha\ and [\Ion{S}{II}]/\Ha\ overlaid on the MDW \Ha\ mosaic, which implies that the nebula is of low excitation. The median [\Ion{N}{II}]/\Ha\ is 1.60, with 71 per\,cent of the fibers between 1.2 and 2.0. The median [\Ion{S}{II}]/\Ha\ is 0.98, with the 16th and 84th percentiles 0.69 and 1.54. Such values are characteristic of an evolved, low-ionization PN rather than of a compact, highly excited object, consistent with the classification of \citet{Fesen1981ApJ...245..131F} for Sh\,2-216.

The spatial distributions of line ratios do not follow the surface-brightness pattern of Figure\,\ref{fig:map_line-flux}. The eastern and north-eastern rim where the relative line fluxes are highest, has the lowest [\Ion{S}{II}]/\Ha. The median is 0.66 at position angles 0$^{\circ}$--45$^{\circ}$ from the WD and 0.77 at 45$^{\circ}$--90$^{\circ}$ (north through east). The faint south-western envelope has a median [\Ion{S}{II}]/\Ha\ of 1.25 (position angles 135$^{\circ}$--225$^{\circ}$). A thin locus of sightlines along the outer eastern and north-western edges of the envelope has a relatively higher [\Ion{S}{II}]/\Ha, and lower relative flux, than the brightness peak of the rim. The highest [\Ion{S}{II}]/\Ha\ values in the map remain those of the faint south-western envelope. The outer boundary is therefore strong in [\Ion{S}{II}]/\Ha, but not bright in the flux maps.

The same contrast appears with projected radius from the WD. The median [\Ion{S}{II}]/\Ha\ rises from 0.70 within 0.4$^{\circ}$ of the star to 0.89--0.98 at 0.4$^{\circ}$--1.0$^{\circ}$, and to $\simeq$\,1.39 beyond 1.0$^{\circ}$. The median [\Ion{N}{II}]/\Ha\ instead peaks at intermediate radii (1.64--1.74 at 0.4$^{\circ}$--1.0$^{\circ}$) and declines to 1.35 outside 1.3$^{\circ}$). The bright rim is more highly ionized than the outer and south-western envelope, which is more strongly weighted toward [\Ion{S}{II}]. Without usable [\Ion{O}{III}] or [\Ion{O}{I}] (Section\,2), a BPT diagram is not constructed here. Instead, Figure\,\ref{fig:smb} places the 532 fibers on the SMB diagram using [\Ion{N}{II}]$\lambda$6584, as in \citet{Kniazev2008MNRAS.384.1045K}. The dashed line is their classification criterion log([\Ion{S}{II}]/\Ha)\,=\,0.63\,log([\Ion{N}{II}]$\lambda$6584/\Ha)\,$-$\,0.55, with PNe below the line. While all 532 fibers of Sh\,2-216 lie above that line, this does not classify Sh\,2-216 as an \Ion{H}{II} region. Their cut was fitted to extragalactic PNe whose [\Ion{S}{II}] is typically weak \citep{Kniazev2008MNRAS.384.1045K}, which is inapplicable to this Galactic evolved [\Ion{S}{II}]-bright PN \citep{Frew2010PASA...27..129F}. \citet{Fesen1981ApJ...245..131F} already identified Sh\,2-216 as an old PN from the same strong [\Ion{N}{II}] and [\Ion{S}{II}]. The bright eastern rim and the faint south-western envelope occupy almost the same region of the diagram, so the cut also does not separate them. 

\subsection{Electron density}

\begin{figure*}
\begin{center}
\includegraphics[width=\textwidth]{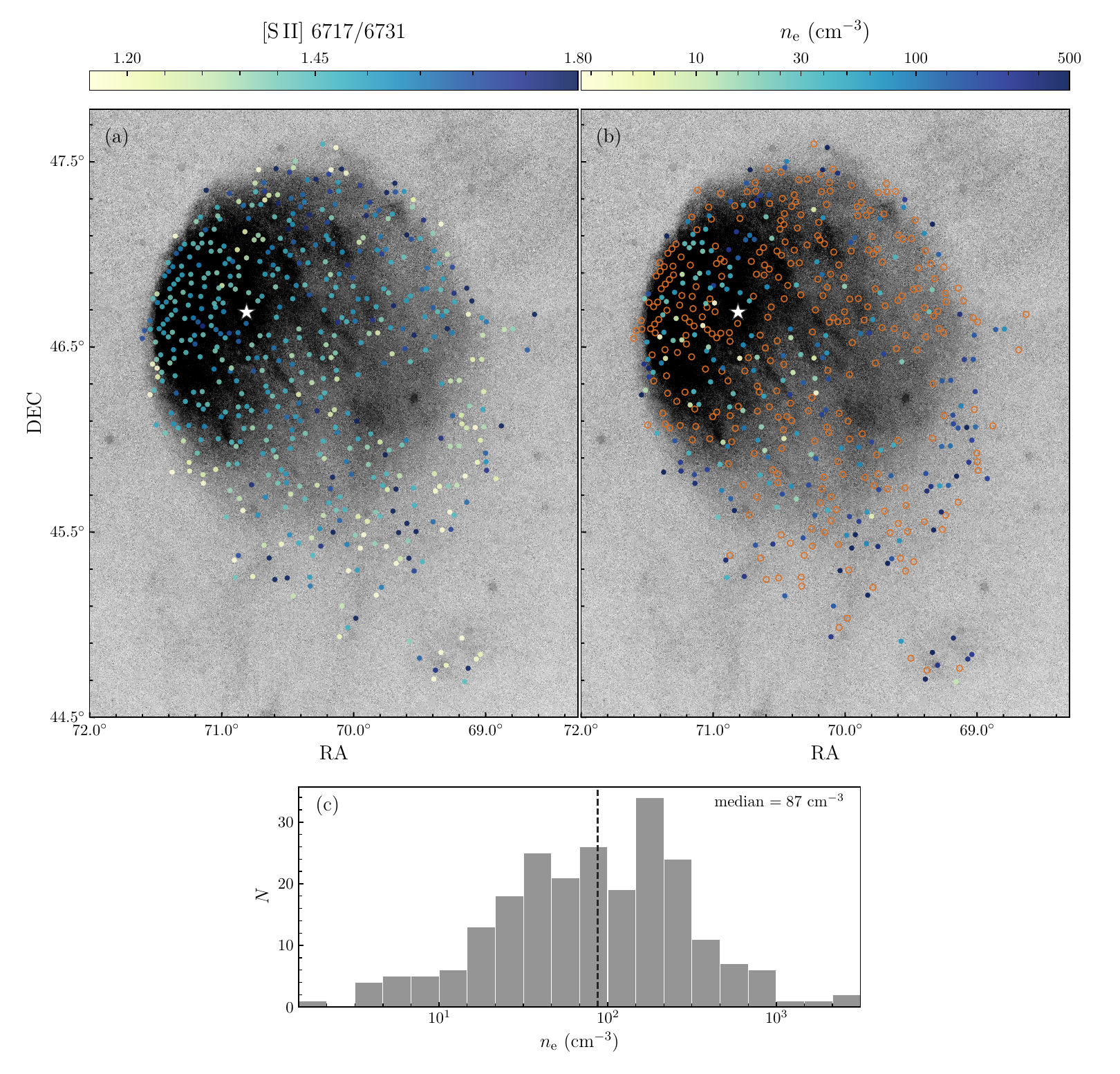} 
\caption{Electron density of the PN Sh\,2-216 from the \Lines{S}{II}{6717,\,6731} doublet in LAMOST MRS-N fiber spectra. Panels show (a) the doublet ratio $I(6717)/I(6731)$, (b) $n_{\mathrm{e}}$ at an assumed $T_{\mathrm{e}}=10^{4}\,\mathrm{K}$, and (c) the histogram of the derived electron densities. Filled circles in panel (b) are colour-coded by $n_{\mathrm{e}}$ on a logarithmic scale; orange open circles mark fibers at or above the low-density limit ($I(6717)/I(6731)\simeq$\,1.45), which provide only upper limits. The dashed line in panel (c) marks the median of the determined densities (87\,$\mathrm{cm^{-3}}$).}
\label{fig:map_ne}
\end{center}
\end{figure*}

The electron density is obtained from the line intensity ratio of the \Lines{S}{II}{6717,\,6731} doublet (i.e. $R_{\mathrm{[\Ion{S}{II}]}}$\,=\,$I(6717)/I(6731)$), using \textsc{PyNeb} \citep{Luridiana2015A&A...573A..42L} at an assumed \(T_{\mathrm{e}}=10^{4}\,\mathrm{K}\). At this temperature the theoretical low-density limit is $R_{\mathrm{[\Ion{S}{II}]}}$\,$\simeq$\,1.45. Figure\,\ref{fig:map_ne} shows the spatial distribution of $R_{\mathrm{[\Ion{S}{II}]}}$, the implied $n_{\mathrm{e}}$, and the histogram of the derived electron densities.

The nebula Sh\,2-216 lies close to that low-density limit, with a median $R_{\mathrm{[\Ion{S}{II}]}}$ of 1.47. Of the 532 fibers, 57 per cent have $R_{\mathrm{[\Ion{S}{II}]}}$ above the low-density limit ($\simeq1.45$ at $10^4\,\mathrm{K}$) and yield only upper limits on $n_e$. This is the low-density regime of Sh~2-216, not a failure of the Gaussian fits. The out-of-range sightlines are not confined to the faintest fibres, the bright eastern rim is also mostly at the limit. Among those fibers with available $n_e$ the median value is 87\,$\mathrm{cm^{-3}}$. Furthermore, the median $n_e$ is $\simeq40\,\mathrm{cm}^{-3}$ on the rim and $\simeq90$--$190\,\mathrm{cm}^{-3}$ in the south-west. These two medians are taken only among fibers with a finite $n_e$, and they are not medians of upper limits. The corresponding median ratios are closer together than those densities suggest (theoretical $R=1.39$ and $1.20$ at $n_e=40$ and $190\,\mathrm{cm}^{-3}$). The difference $\Delta R=0.19$ is comparable to the median ratio uncertainty of 0.11. We therefore do not treat $40$ versus $190\,\mathrm{cm}^{-3}$ as a highly significant density contrast. Both values remain around $10^2\,\mathrm{cm}^{-3}$. Furthermore, repeating the calculation at \(T_{\mathrm{e}}=8000\) and 12\,000\,$\mathrm{K}$ changes the median only to 77 and 91\,$\mathrm{cm^{-3}}$, respectively. Thus the conclusion that the gas is highly rarefied does not depend on the adopted temperature. 

The spatial pattern is consistent with Section\,3.2 and does not follow the surface-brightness distribution of Figure\,\ref{fig:map_line-flux}. Where $n_{\mathrm{e}}$ can be measured, the median is $\simeq$\,40\,$\mathrm{cm^{-3}}$ at position angles 0$^{\circ}$--90$^{\circ}$ from the WD (north through east, the bright rim) and $\simeq$\,90\,$\mathrm{cm^{-3}}$ at 135$^{\circ}$--225$^{\circ}$ (the south-western envelope). The same contrast appears with projected radius. The measurable median is $\simeq$\,40\,$\mathrm{cm^{-3}}$ within 0.4$^{\circ}$ of the star and $\simeq$\,190\,$\mathrm{cm^{-3}}$ beyond 1$^{\circ}$. In all of these bins more than 40\% of the fibers remain at the low-density limit. There is no evidence for a significant enhancement of $n_{\mathrm{e}}$ in the bright eastern rim. The east--west brightness contrast is therefore not due to a local increase in $n_{\mathrm{e}}$. The outer and south-western envelope, where [\Ion{S}{II}]/\Ha\ is highest, is still rarefied and only modestly denser than the rim. These densities are one to two orders of magnitude below those typical of young, compact PNe ($n_{\mathrm{e}}\sim 10^{3}$--$10^{4}\,\mathrm{cm^{-3}}$) \citep{Osterbrock2006agna.book.....O}.

\subsection{Radial velocity field}

\begin{figure}
\begin{center}
\includegraphics[width=0.8\columnwidth]{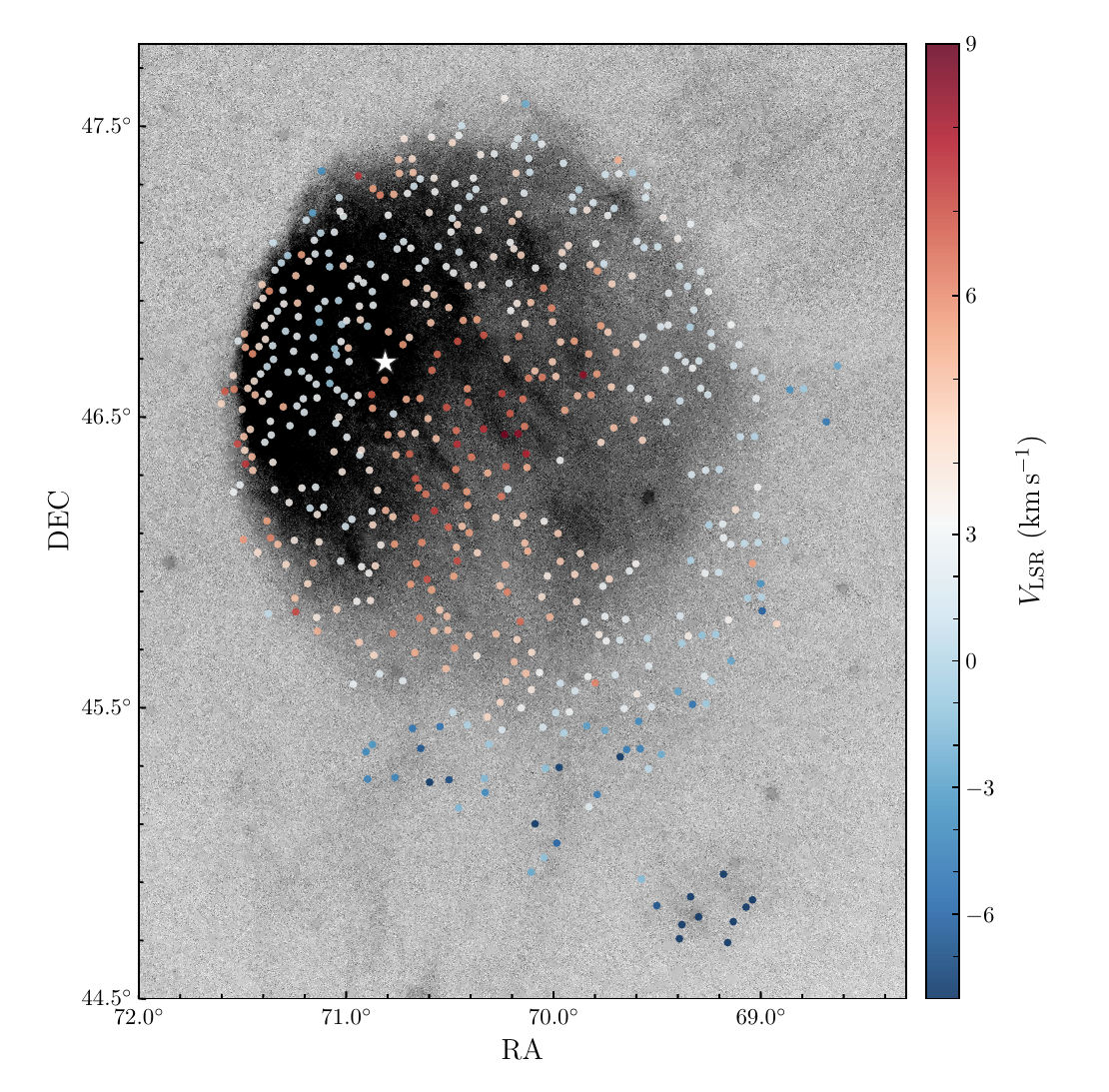} 
\caption{Radial velocity field of the PN Sh\,2-216 from LAMOST MRS-N fiber spectra. Filled circles are colour-coded by $V_{\mathrm{LSR}}$. The colour scale diverges about the median velocity ($+$3.3\,\kms). It is linear from $-$8 to $+$3.3\,\kms and, separately from $+$3.3 to $+$9 \kms, and these two intervals each occupy half of the colour bar. The overlaid grey-scale image is the MDW \Ha\ mosaic. The white star marks the central star WD 0439$+$466.}
\label{fig:map_RV}
\end{center}
\end{figure}

\begin{figure}
\begin{center}
\includegraphics[width=0.9\columnwidth]{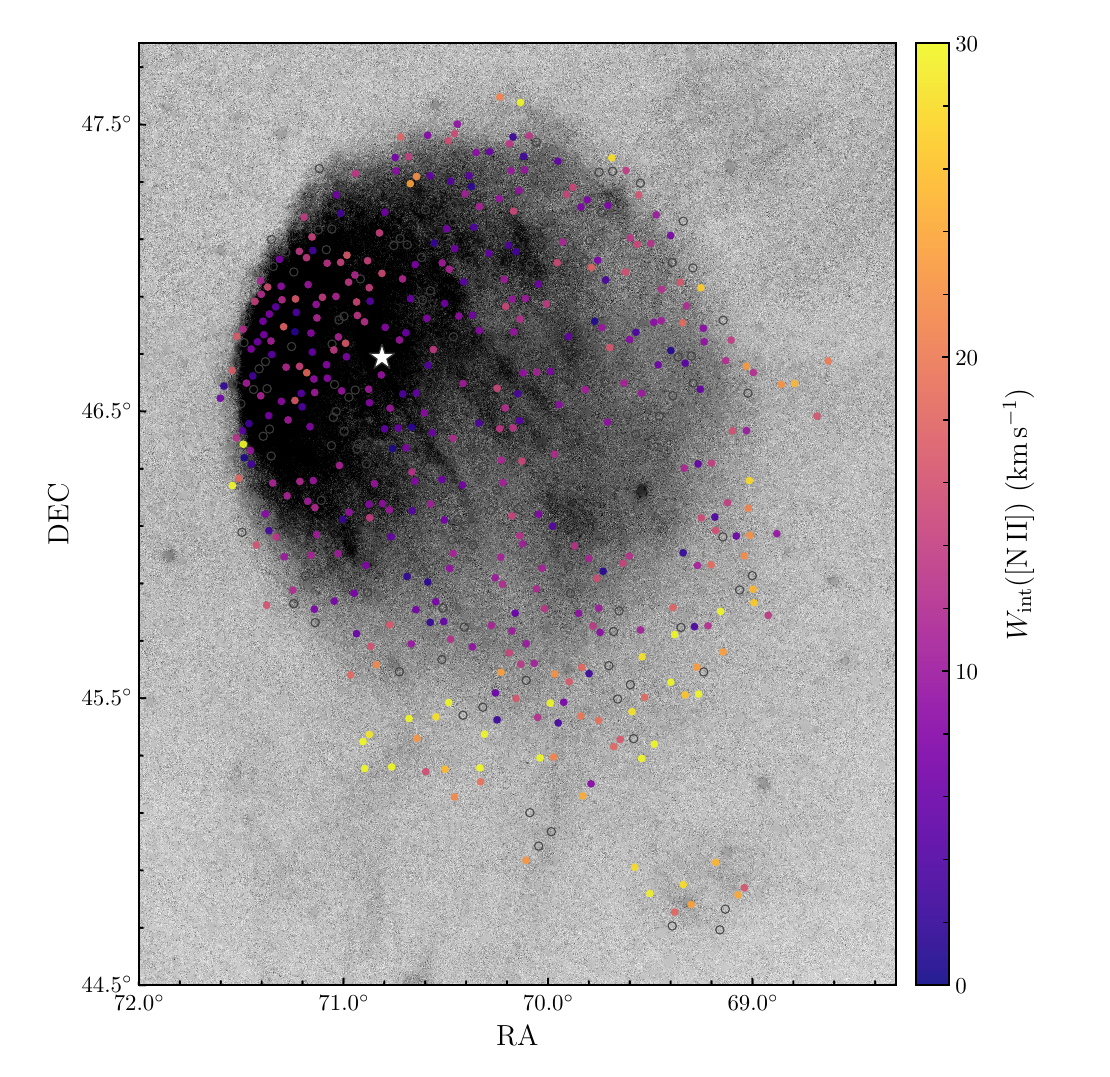} 
\caption{Intrinsic [\Ion{N}{II}]$\lambda$6584 line width of the PN Sh\,2-216 from LAMOST MRS-N fiber spectra. $W_{\mathrm{int}}$ is the observed FWHM after subtraction of OH $\lambda$6554 instrumental profile quadrature (Section\,3.5). Filled circles are colour-coded by $W_{\mathrm{int}}$ on a linear scale from 0 to 30\,\kms. Open circles mark the unresolved fibers, which are narrower than the instrumental profile. The overlaid grey-scale image is the MDW \Ha\ mosaic. The white star marks the central star WD 0439$+$466.}
\label{fig:map_width}
\end{center}
\end{figure}

RVs are measured from the Gaussian centroid of [\Ion{N}{II}] $\lambda$6584 and converted to the LSR using the solar motion of \citet{Reid2019ApJ...885..131R}. Figure\,\ref{fig:map_RV} shows the resulting $V_{\mathrm{LSR}}$ map for the same 532 fibers as in Sections~3.2 and 3.3. The median velocity uncertainty is 0.29\,$\mathrm{km\,s^{-1}}$ (16th--84 percentiles 0.17--1.01\,\kms). This is the internal fitting error, not the absolute RV accuracy. After sky-line recalibration \citep{Ren2021RAA....21...51R} the realistic precision for comparing fibers should be $\sim$\,1\,\kms. From Figure\,\ref{fig:map_RV}, the nebula Sh\,2-216 is kinematically quiet. The median $V_{\mathrm{LSR}}$ is $+$3.3\,$\mathrm{km\,s^{-1}}$, which we adopt as the systemic velocity. Most fibers lie between $0$ and $+$6\,$\mathrm{km\,s^{-1}}$. The full range is only $-$13 to $+$9\,$\mathrm{km\,s^{-1}}$, and just 15 fibers depart from the systemic velocity by more than 10\,$\mathrm{km\,s^{-1}}$. This narrow distribution is the projected velocity field of a slowly expanding, evolved envelope with no sign of a high-speed outflow.

Spatially the bright eastern rim and the main body of the envelope remain close to the systemic velocity (median $+$2.5\,\kms\ at position angles 0$^{\circ}$--90$^{\circ}$ from the WD). The only systematic shift is at large projected radius, where the faint southern and south-western envelope becomes blueshifted, with a median $V_{\mathrm{LSR}}\simeq$\,$-$0.5\,\kms at 1.3$^{\circ}$--1.6$^{\circ}$ and $\simeq$\,$-$10.9\,\kms\ beyond 2.0$^{\circ}$. That outer gas is the same as the high-[\Ion{S}{II}]/\Ha\ envelope in Section\,3.2. While the bright rim remains near systemic velocity. The small line-of-sight velocity amplitude is consistent with the expansion limit $v_{\mathrm{exp}}<$4\,\kms\ reported by \citet{Reynolds1985ApJ...288..622R}.

\subsection{Intrinsic line widths}

The intrinsic line width is obtained by subtracting the instrumental profile in quadrature \citep{Ma2026RAA....26e5010M}, $W_{\mathrm{int}}=\sqrt{(W_{\mathrm{obs}})^{2}-(W_{\mathrm{inst}})^{2}}$ when $W_{\mathrm{obs}}>W_{\mathrm{inst}}$; otherwise the line is unresolved. $W_{\mathrm{obs}}$ is the observed FWHM of the fitted Gaussian. $W_{\mathrm{inst}}$ is the FWHM of the $\lambda$6554 OH sky line in the same spectrum. We do not adopt a single median instrument width for the whole nebula, because the MRS-N instrumental profile varies from fiber to fiber.

We measure the line widths primarily from [\Ion{N}{II}]$\lambda$6584, the same line as in Section ~3.4. The same deconvolution applied to \Ha\ and to [\Ion{S}{II}] gives systematically different $W_{\mathrm{int}}$, with medians of 25, 11, 17\,\kms\ for \Ha, [\Ion{N}{II}] and [\Ion{S}{II}] respectively. The larger \Ha\ width is expected from thermal broadening (FWHM $\simeq$\,21\,\kms\ for hydrogen at $T_{\mathrm{e}}=10^{4}\,\mathrm{K}$, versus $\simeq$\,6\,\kms\ for N$^{+}$) \citep{Osterbrock2006agna.book.....O}. We therefore do not use \Ha\ to characterise the non-thermal motions. The [\Ion{S}{II}] lines are somewhat broader than [\Ion{N}{II}], consistent with a contribution from the more extended, lower-ionization gas in Section\,3.2.

Of the 532 fibers, 385 (72\,per\,cent) have deconvolved [\Ion{N}{II}] widths. The median $W_{\mathrm{obs}}$ is 36\,\kms (against a median $W_{\mathrm{inst}}$ about 35\,\kms), which means that the typical line is only marginally broader than the instrumental profile. After the instrumental term is removed, $W_{\mathrm{int}}$ still includes thermal broadening, expansion along the line of sight, and turbulence or other unresolved motions. For N$^{+}$ the thermal FWHM is $\simeq$\,6\,\kms, subtracting that contribution in quadrature from the median $W_{\mathrm{int}}$ of 11\,\kms\ (most values 6\,--\,18\,\kms) leaves a residual $\simeq$\,9.2\,\kms. And the subtraction for \Ha\ (median $W_{\mathrm{int}}$\,=\,25\,\kms, thermal FWHM 21.4\,\kms) leaves $\simeq$\,12.9\,\kms. 
Those residuals are comparable to the instrumental resolution and are not significant. The median uncertainty on an individual $W_{\mathrm{int}}$ is $\simeq$\,7\,\kms\ because $W_{\mathrm{obs}}$ and $W_{\mathrm{inst}}$ are so close. 

The resolved subsample is also biased toward broader lines. $W_{\mathrm{int}}$ is therefore an upper characterisation of the intrinsic width at R\,$\sim$\,7500 , not a detection of turbulence or expansion. Combined with the narrow $V_{\mathrm{LSR}}$ distribution in Section\,3.4, the [\Ion{N}{II}] widths imply that expansion and turbulence along the line-of-sight remain small, as expected for a slowly expanding evolved PN.

Figure\,\ref{fig:map_width} shows the map of the line widths. Filled circles are the deconvolved values, while open circles are the unresolved fibers. There is no systematic difference between the bright rim and the south-western envelope ([\Ion{N}{II}] medians 12 and 11\,\kms). Sightlines at large projected radius are somewhat broader (median $\simeq$\,17\,\kms\ beyond 1$^{\circ}$), coinciding with the faint, [\Ion{S}{II}]-strong, blueshifted outer gas. Given the marginal resolution we do not interpret this as a distinct high-velocity component. 

\section{Discussion}

\subsection{A rarefied low-excitation nebula}

The line ratios in Section\,3.2 and the electron densities in Section\,3.3 establish Sh\,2-216 as a nearby, evolved PN whose ionized gas is of low excitation and highly rarefied. On a typical sightline [\Ion{N}{II}] is stronger than \Ha\ (median [\Ion{N}{II}]/\Ha\,=\,1.60) and [\Ion{S}{II}]/\Ha\ is of order unity (median 0.98, see Figure\,\ref{fig:map_line-ratio}). Compact high-excitation PNe are instead dominated by [\Ion{O}{III}], with much weaker [\Ion{N}{II}] and [\Ion{S}{II}] relative to \Ha. Usable [\Ion{O}{III}] is not available (Section\,2), but the \Ha--[\Ion{N}{II}]--[\Ion{S}{II}] spectrum already matches the spectrophotometric classification of \citet{Fesen1981ApJ...245..131F} and extends it from a few slit positions to the full angular extent of the nebula.

The electron densities are those expected once such a nebula has grown to parsec scale. Adopting the Gaia DR3 distance of 127\,pc, the angular diameter of 1.6$^{\circ}$ \citep{Tweedy1995ApJ...447..257T} corresponds to $\simeq$\,3.5\,pc. Young and compact PNe commonly have $n_{\mathrm{e}}$\,$\sim$\,10$^{3}$--10$^{4}\,\mathrm{cm^{-3}}$ \citep{Osterbrock2006agna.book.....O}. Among the 229 sightlines that yield a unique [\Ion{S}{II}] density the median is 87\,$\mathrm{cm^{-3}}$; more than half of the fibers remain at or above the low-density limit, so the typical density is $\lesssim 10^{2}\,\mathrm{cm^{-3}}$ (Figure\,\ref{fig:map_ne}). And that conclusion does not depend on the assumed $T_{\mathrm{e}}=10^{4}\,\mathrm{K}$ (see Section\,3.3). At the spectroscopic age of the CS ($\sim 6.6\times 10^{5}\,\mathrm{yr}$) \citep{Napiwotzki1999A&A...350..101N}, a PN of this radius is expected to be highly rarefied as observed.

The spatial pattern of the line ratios is consistent with a single photoionized envelope. [\Ion{S}{II}]/\Ha\ increases with projected radius from WD\,0439$+$466, whereas [\Ion{N}{II}]/\Ha\ peaks at intermediate radii and declines in the outermost fibers (Section\,3.2). This matches the usual ionization stratification of a photoionized PN \citep{Osterbrock2006agna.book.....O}. In that stratification, N$^{+}$ occupies a thick zone inside the ionization front, and S$^{+}$ is weighted toward the partially ionized outer layer. The south-western and outer envelope has a higher [\Ion{S}{II}]/\Ha\ than the bright eastern rim, yet both remain of order  $n_{\mathrm{e}}$\,$\sim$\,10$^{2}$\,$\mathrm{cm^{-3}}$, and many sightlines lie at the low-density limit. The maps therefore describe one rarefied envelope in which the gas is more highly ionized toward the CS and less ionized in the outer gas.

\subsection{The limb-brightened rim}

The eastern to north-eastern rim is the brightest part of Sh\,2-216 in the MDW \Ha\ mosaic and in the relatively calibrated MRS-N emission-line fluxes (Figure\,\ref{fig:map_line-flux}). Together with the displacement of WD\,0439$+$466 toward that rim, this is the morphological signature of PN--ISM interaction \citep{Tweedy1995ApJ...447..257T}. The line ratio maps do not follow the surface-brightness distribution. The same sightlines that are brightest in \Ha, [\Ion{N}{II}] and [\Ion{S}{II}] have the lowest [\Ion{S}{II}]/\Ha\ in the sample (Figure\,\ref{fig:map_line-ratio}). The density map shows no significant enhancement of $n_{\mathrm{e}}$ in the bright rim ( Figure\,\ref{fig:map_ne}). Thus the bright rim cannot be interpreted as a layer of shock-compressed high-density gas.

A radiative shock at the leading edge would be expected to do the opposite. It would compress the downstream gas and extend the partially ionized zone, so the optical rim would be denser and stronger in [\Ion{S}{II}] relative to \Ha\ than the fainter envelope, and offset in RV from the unshocked body of the nebula \citep{Dopita1996ApJS..102..161D,Wareing2007MNRAS.382.1233W}. But actually none of these conditions is met. At position angles 0$^{\circ}$--90$^{\circ}$ from the WD (north through east) the median [\Ion{S}{II}]/\Ha\ is 0.66--0.77, compared with 1.25 in the faint south-western envelope. And the measurable median density is $\simeq$\,40\,$\mathrm{cm^{-3}}$ on the rim and $\simeq$\,90\,$\mathrm{cm^{-3}}$ in the south-west. Furthermore, the rim remains within 1\,$\mathrm{km\,s^{-1}}$ of the systemic velocity (Section\,3.4). [\Ion{N}{II}]/\Ha\ likewise does not peak on the brightest gas, while it is highest at intermediate projected radii and declines outward (Section\,3.2). If the optical brightness of the rim were due to a radiative shock, [\Ion{S}{II}]/\Ha\ and $n_{\mathrm{e}}$ would be higher there than in the fainter envelope, while actually the opposite is observed. Furthermore, the median relative $F(\Ha)$ is a factor of $\sim$\,2.6 higher east of the WD than west of it (Figure\,\ref{fig:map_line-flux}), yet the measurable densities are lower on the east. The rim is therefore bright because of path length along a limb-brightened rim, not because the gas is compressed. 

The only region where [\Ion{S}{II}]/\Ha, $n_{\mathrm{e}}$ and $V_{\mathrm{LSR}}$ all shift in the sense of a possible weak cooling layer is the faint outer envelope south and south-west of the WD ([\Ion{S}{II}]/\Ha\,$\simeq$\,1.25\,--\,1.39, measurable $n_{\mathrm{e}}$\,$\simeq$\,90\,--\,190\,$\mathrm{cm^{-3}}$, a blueshift of a few \kms; see Sections\,3.2\,--\,3.4). Even there the gas remains at $\sim 10^{2}\,\mathrm{cm^{-3}}$, and the line ratios can still be explained by the photoionization gradient of Section\,4.1. But a weak shock or mixing with the ambient ISM in that envelope cannot be excluded from the present red-channel data. 

\subsection{Kinematics and the WZO 3 geometry}

The bright rim has a median $V_{\mathrm{LSR}}$\,$\simeq$\,$+$2.5\,\kms, within 1\,\kms\ of the median of the whole sample ($+$3.3\,\kms; Figure\,\ref{fig:map_RV}). For this thin rim seen nearly edge-on, the expansion lies close to the plane of the sky and the line centroid stays near systemic even if the nebula is still expanding. The velocity field is kinematically quiet, with most fibers lying within a few \kms\ of $+$3.3\,\kms. The small line-of-sight amplitude agrees with $v_{\mathrm{exp}}<$4\,\kms\ \citep{Reynolds1985ApJ...288..622R}. While in the south and south-west of the WD, the faint envelope is blueshifted, with median $V_{\mathrm{LSR}}$\,$\simeq$\,$-$0.5\,\kms\ at $1.3^{\circ}$\,--\,$1.6^{\circ}$ and $\simeq$\,$-$10.9\,\kms\ beyond 2.0$^{\circ}$. These are the same fibers that carry the highest [\Ion{S}{II}]/\Ha\ (Section\,4.2). The eastern rim is neither accelerated nor broadened relative to that envelope (Sections\,3.4 and 3.5).

This geometry matches stage 3 of the Wareing--Zijlstra--O'Brien (WZO) sequence \citep{Wareing2007MNRAS.382.1233W}. The nebula has begun to be stripped by ram pressure, the CS lies closer to the upstream rim, and the geometric centre of the ionized gas shifts downstream. Proper-motion work already placed WD\,0439$+$466 off the geometric centre of Sh\,2-216, with a travel time of about \(45\,000\,\mathrm{yr}\) \citep{Kerber2004A&A...420..207K}. The offset is much shorter than the stellar age \citep{Napiwotzki1999A&A...350..101N} and is the interaction timescale, not the age of the PN. \citet{Wu2011AJ....141..104W} assigned Sh\,2-216 to the thin-disk population and to WZO\,3 on astrometric grounds, while the MRS-N maps give the same geometry in emission. The CS is adjacent to the bright eastern rim, the faint south-western envelope is more extended, and the only coherent velocity shift is in that downstream envelope. The blueshift is only a few \kms, so it is not interpreted as the speed of a downstream wake. At these velocities the downstream gas may have been only mildly displaced, or it may simply be the outer [\Ion{S}{II}]-weighted zone at a slightly different line-of-sight velocity. Either interpretation is consistent with a slow rarefied PN in the WZO\,3 stage. 

\subsection{Shaping by a magnetized ISM}

The eastern rim is sharp and bright, yet the gas there is rarefied, near systemic velocity, and of lower [\Ion{S}{II}]/\Ha\ than the outer envelope (Sections\,4.2 and 4.3). \citet{Tweedy1995ApJ...447..257T} argued that a magnetized ISM, rather than thermal or ram pressure alone, dominates the shaping of Sh\,2-216. \citet{Wu2011AJ....141..104W} recovered the observed PN--ISM geometry only when a magnetic field was included. \citet{Ransom2008ApJ...684.1009R} derive a line-of-sight magnetic field in the interaction region of $5.0\,\pm\,2.0\,\mu\mathrm{G}$, and the radio arc coincides with the optical rim.

The MRS-N maps show a photoionized rim with no compressed, cooled leading edge. This kinematic and ionization structure is consistent with the magnetized-ISM picture of  \citet{Tweedy1995ApJ...447..257T,Wu2011AJ....141..104W}. Whether the faint outer envelope of Sh\,2-216 contains a weak shock cannot be determined without [\Ion{O}{I}] or [\Ion{O}{III}] line observations. The leading rim is therefore consistent with shaping by a magnetized ISM, rather than a radiative shock. 

\section{Conclusions}

We have mapped Sh\,2-216 with LAMOST MRS-N spectra at R\,$\sim$\,7500. After the selection cuts, more than 500 MRS-N fibers cover the whole nebula in \Ha, [\Ion{N}{II}] and [\Ion{S}{II}], giving maps of relative flux, line ratios, $n_{\mathrm{e}}$, $V_{\mathrm{LSR}}$ and intrinsic line widths. 

Sh\,2-216 is a nearby evolved low-excitation PN, with median [\Ion{N}{II}]/\Ha\,=\,1.60 and [\Ion{S}{II}]/\Ha\,=\,0.98. At 127\,pc it is $\simeq$\,3.5\,pc across, and the typical electron density is $\lesssim 10^{2}\,\mathrm{cm^{-3}}$. The optically bright eastern rim has the lowest [\Ion{S}{II}]/\Ha. There is no evidence for a significant enhancement of $n_{\mathrm{e}}$ in the rim. Its brightness is due to path length along the limb-brightened rim, not to shock compression. A weak shock in the faint outer envelope cannot be excluded, but even there $n_{\mathrm{e}}$ remains $\sim 10^{2}\,\mathrm{cm^{-3}}$. The velocity field is kinematically quiet, with systemic $V_{\mathrm{LSR}}=+3.3$\,\kms. The radial velocity amplitude is compatible with $v_{\mathrm{exp}}<4$\,\kms\ \citep{Reynolds1985ApJ...288..622R}. The geometry is that of WZO\,3 \citep{Wareing2007MNRAS.382.1233W}. 

The leading rim of the nebula is consistent with shaping by a magnetized ISM. The ionized gas along the leading rim is rarefied and photoionized, and a bow-shaped \Ha\ rim should not be taken as a radiative shock until the line ratios and $n_{\mathrm{e}}$ are mapped. Whether the faint outer envelope of Sh\,2-216 contains a weak shock cannot be determined without [\Ion{O}{I}] or [\Ion{O}{III}] line observations. For other evolved PNe, the same line-ratio and $n_{\mathrm{e}}$ maps should be required to distinguish a limb-brightening from shock compression.

\authorcontributions{Conceptualization, Juan-Juan Ren; Formal analysis, Juan-Juan Ren; Resources, Wei Zhang, Chao Liu, Chao-Jian Wu, Jian-Jun Chen and Hong Wu; Writing---original draft, Juan-Juan Ren; Writing---review and editing, Wei Zhang, Chao-Jian Wu; Project administration, Chao Liu; Funding acquisition, Chao Liu. All authors have read and agreed to the published version of the manuscript.
}

\funding{This research was funded by National Key R\&D Program of China grant No. 2025YFF0511000, the China Manned Space Program with grant no. CMS-CSST-2025-A19, National Natural Science Foundation of China (Nos. 12090041, 12090040), and the National Key R\&D Program of China grant (Nos. 2021YFA1600401 and 2021YFA1600400). This work is also supported by the National Astronomical Observatories of the Chinese Academy of Sciences, under Project No. E4TQ6801.}

\dataavailability{The LAMOST MRS-N spectra analyzed in this study have not yet been publicly released. Their public release follows the LAMOST MRS-N survey policy \cite{Wu2021RAA....21...96W,Wu2022RAA....22g5015W}, and at present there is no public archive URL for these nebular spectra. Until that release, the reduced one-dimensional spectra of the 532 fibres analyzed here are available from the corresponding author on request. The emission-line measurements derived from these spectra are available from the corresponding author. The NSNS images, MDW \Ha\ images and Gaia DR3 astrometry used in this study are public.} 

\acknowledgments{\textls[-15]
	{This work made use of the data from LAMOST (Large Sky Area Multi-Object Fiber Spectroscopic Telescope, also known as the Guoshoujing Telescope) (https://cstr.cn/31118.02.LAMOST). LAMOST is a Chinese national mega-science facility, operated by National Astronomical Observatories, Chinese Academy of Sciences. This research has made use of the HASH PN database at hashpn.space. Funding for the MDW Survey Project has been provided by the Michele and David Mittelman Family Foundation. David R. Mittelman, Dennis di Cicco, and Sean Walker are founding members of the survey and made possible the acquisition and reduction of the data. The Columbia University Astronomy Department is responsible for the final data reduction, calibration, and dissemination of the survey data. This work has made use of data from the European Space Agency (ESA) mission {\it Gaia} (\url{https://www.cosmos.esa.int/gaia}), processed by the {\it Gaia} Data Processing and Analysis Consortium (DPAC, \url{https://www.cosmos.esa.int/web/gaia/dpac/consortium}). Funding for the DPAC has been provided by national institutions, in particular the institutions participating in the {\it Gaia} Multilateral Agreement.}}

\conflictsofinterest{The authors declare no conflicts of interest.} 

\begin{adjustwidth}{-\extralength}{0cm}

\reftitle{References}

\bibliography{ms} 

\PublishersNote{}
\end{adjustwidth}
\end{document}